\documentclass[11pt,a4paper]{article}
\usepackage[margin=26mm,top=24mm,bottom=25mm]{geometry}
\usepackage[T1]{fontenc}
\usepackage{lmodern,microtype,amsmath,amssymb,amsthm}
\usepackage{booktabs,caption}
\usepackage{xcolor,tikz}
\usetikzlibrary{calc,arrows.meta}
\definecolor{ink}{HTML}{153A56}
\definecolor{sea}{HTML}{007770}
\definecolor{ochre}{HTML}{915505}
\usepackage[hypertexnames=false,bookmarksnumbered,colorlinks,linkcolor=ink,citecolor=sea,urlcolor=sea]{hyperref}
\hypersetup{pdftitle={A 3/2-Approximation for Matching Augmentation Relative to the Cut LP},
 pdfauthor={Morteza Alimi and Tobias M\"omke}}
\newtheorem{theorem}{Theorem}[section]
\newtheorem{lemma}[theorem]{Lemma}
\newcommand{\HH}{\mathcal H}
\newcommand{\DD}{\mathcal D}
\title{A $3/2$-Approximation for Matching Augmentation\\ Relative to the Cut LP}
\author{Morteza Alimi \qquad Tobias M\"omke\\[3pt]
 \small Institute of Computer Science, University of Augsburg, Germany\\
 \small\texttt{morteza.alimi@uni-a.de}\qquad
 \small\texttt{moemke@informatik.uni-augsburg.de}}
\date{}
\begin{document}
\lefthyphenmin=2 \righthyphenmin=3
\maketitle

\begin{abstract}
In the Matching Augmentation Problem we are given a matching and a
set of links on the same vertex set. We seek a minimum number of links
whose addition makes the graph 2-edge-connected. We give a deterministic
polynomial-time algorithm that computes a solution of cost at most
$3/2$ times the optimum of the standard cut LP. This improves the
$13/8$-approximation of Garg, Hommelsheim, and Megow, who compare with
the integral optimum. Our algorithm takes only the graph as input.

We grow a subgraph by adding alternating ears. In an auxiliary
graph, an ear through $t$ new pairs costs $t+1$ links. How do we pay
for the extra link? We use a matching on representatives of the pairs
to divide the possible first and last links into two classes.
Every ear joining the classes gives the required saving. A second
matching, on the individual vertices, finds such an ear.

We also give a lower bound of $42/31$ on the integrality gap, even for
simple graphs with a perfect free matching. On instances admitting a
half-integral optimum the gap is exactly $4/3$. The results, including
the polynomial running times, have been formalized in Lean~4.
\end{abstract}

\section{Introduction}\label{sec:intro}

Suppose we want to buy a 2-edge-connected spanning subgraph of a given
graph and each edge costs one. We have to buy at least as many edges as
there are vertices. How does the problem change if we are given a
matching for free?

Consider a perfect matching on $2m$ vertices, where $m\ge3$.
We need at least $m$ more edges, since every vertex still needs one
more incident edge. If we
attain the bound, the edges we bought form another perfect matching,
and the two matchings together form a Hamiltonian cycle. Contracting
the free edges seems natural. In the contracted graph we are looking
for a cycle on $m$ vertices. There is, however, a condition on every
two consecutive edges of this cycle. At their common
contracted vertex they have to use opposite ends of the corresponding
free edge. Our algorithm uses matchings both to choose which contracted vertices to
visit together and to find paths satisfying these endpoint conditions.

\paragraph{The problem.}
In the \emph{Matching Augmentation Problem} (MAP) we are given a finite
undirected loopless multigraph $G=(V,M\mathbin{\dot\cup}E)$ on at least
two vertices. The free edges form a matching $M$, possibly empty.
Each edge in $E$ is called a \emph{link} and costs one. Parallel edges
have distinct labels, each available once. We seek a minimum-cardinality
set $P\subseteq E$ such that $(V,M\cup P)$ is 2-edge-connected, that is,
connected and without bridges. We assume that the full graph has this
property. This is equivalent to feasibility and can be tested in linear time.

For $\varnothing\ne S\subsetneq V$, let $\delta S$ be the set of edges
with exactly one endpoint in $S$. We abbreviate $\delta\{v\}$ to $\delta v$
and use subscripts to restrict the edge set. Write $x(B)=\sum_{e\in B}x_e$ for $B\subseteq E$. Every feasible
solution has at least two edges in each cut. The standard cut relaxation is
\begin{equation}\label{LP}\tag{LP}
 L^*=\min\bigl\{ x(E) \,\bigm|\,
  x(\delta_E S)+|\delta_M S|\ge 2\ \text{for all }\varnothing\ne S\subsetneq V,
  \quad x\in[0,1]^E\bigr\}.
\end{equation}
We denote the integral optimum by $I$. The integrality gap is the
supremum of $I/L^*$ over feasible instances.

\paragraph{Our results.}
We give a combinatorial algorithm for MAP. We use the LP only in the
analysis.
\begin{theorem}\label{thm:main}
There is a deterministic polynomial-time algorithm that, given a feasible
MAP instance, returns a feasible set $P$ of links satisfying
\[
             |P|\le \tfrac32 x(E)
       \qquad\text{for every feasible real vector $x$ of~\eqref{LP}.}
\]
\end{theorem}
In particular, $|P|\le \tfrac32 L^*\le\tfrac32 I$. If a feasible vector
$x$ is given and we want to use only links in its support, we can first
discard the zero-valued links. The upper bounds $x_e\le1$ ensure that
the remaining graph is feasible.

How close is $3/2$ to the integrality gap of~\eqref{LP}?
Adapting a classical TSP example, Bamas, Drygala, and
Svensson~\cite[Theorem~2]{BDS} obtained a ratio of $4/3$ for MAP.
Their instance consists of two triangles joined by a free perfect matching.
We obtain a larger lower bound.
\begin{theorem}\label{thm:lower}
For every integer $k\ge2$ there is a simple graph on $10k-4$ vertices
with a perfect free matching for which
\[
 I=7k-3,\qquad L^*=\frac{31k}{6}-\frac{19}{9}+
                   \frac{1}{9}\left(-\frac12\right)^k .
\]
The optimum of~\eqref{LP} is unique and its least common denominator
is $2^k$. For every $c<42/31$ there are arbitrarily large such
instances with $I>cL^*$.
\end{theorem}

In the example of Bamas, Drygala, and Svensson, assigning $1/2$ to
each link is optimal. Can a half-integral solution give a larger gap?
The following result answers this question. For the rounding algorithm
we may even allow an arbitrary graph of free edges.
\begin{theorem}\label{thm:half}
Let $M$ be any set of mandatory edges. Given a feasible half-integral
solution $x$ of~\eqref{LP}, let $E_1$ and $E_{1/2}$ be its sets of
links of value one and one half, respectively. Put $u=|E_1|$ and
$b=|E_{1/2}|$. A deterministic polynomial-time algorithm computes
a feasible set $P$ with
\[
 E_1\subseteq P\subseteq E_1\cup E_{1/2},
 \qquad |P|\le u+\lfloor 2b/3\rfloor
          =\left\lfloor\frac{4x(E)-u}{3}\right\rfloor .
\]
The integrality gap of~\eqref{LP} on MAP instances admitting a
half-integral optimum is exactly $4/3$.
\end{theorem}
The algorithm of Theorem~\ref{thm:half} receives $E_1$ and $E_{1/2}$
as part of the input. The gap statement does not require an algorithm
for finding a half-integral optimum whenever one exists.

Our proof of Theorem~\ref{thm:main} also gives an algorithm for the
following problem. How many copies of vertices must we add to a
connected graph so that deleting any one vertex leaves a perfect
matching? A copy is adjacent to the vertex we copy and to all
its current neighbors. We may copy a vertex several times. Theorem~\ref{thm:copies}
relates the minimum number of copies to the minimum number of even ears
in an ear decomposition after doubling every edge.

\paragraph{Related work.}
For 2-edge-connected spanning subgraphs with nonnegative edge costs,
Khuller and Vishkin~\cite{KV} gave a $2$-approximation. Jain's iterative
rounding algorithm~\cite{Jain} gives the same factor relative to the cut LP.
For MAP, Cheriyan et al.~\cite{CDGKN} gave a $7/4$-approximation.
Cheriyan et al.~\cite{CCDZ} improved the factor to $5/3$, and Garg,
Hommelsheim, and Megow~\cite{GHM} obtained $13/8$ by simultaneous
contractions. These bounds are relative to the integral optimum.%
\footnote{An earlier preprint by \c{C}ivril~\cite{Civril} claimed a
$3/2$-approximation for MAP. The author subsequently extended the claim
to forest augmentation and withdrew the manuscript citing errors in
the main results.}
Bamas, Drygala, and Svensson~\cite{BDS} obtained a $(2-c)$-approximation
relative to~\eqref{LP} for a constant $c>0$. De Azevedo's
thesis~\cite[Theorem~39]{Aze} improves the estimate for $c$.%
\footnote{De Azevedo credits Joseph Cheriyan and Madison Van Dyk
as collaborators on the original results of his thesis.}
In earlier work~\cite{AM} we obtained
a bound of $(59L^*-25)/33$ for MAP.

For half-integral solutions, Bamas, Drygala, and Svensson~\cite[Section~3]{BDS}
stated a bound of $3/2$ and asked whether their algorithm achieves $4/3$.
De Azevedo~\cite[Theorem~41 and Section~4.3.1]{Aze} proved the
$3/2$ bound and studied the effect of breaking ties in the depth-first search.
Theorem~\ref{thm:half} achieves $4/3$ by a different algorithm.

For nonnegative costs and half-integral solutions, de Azevedo's
thesis~\cite[Theorem~20]{Aze} gives a bound of $5/3$. When the edges
of value one connect all vertices, it suffices to cover their bridge
cuts. In this case de Azevedo~\cite[Theorem~26]{Aze} obtains $4/3$
by applying the laminar covering theorem of Cheriyan, Jord\'an, and
Ravi~\cite{CJR}.
See also Hommelsheim and Kollenberg~\cite[Theorem~5.14 and
Lemma~B.2]{HK}. When the unit edges are disconnected, we also have to
find two links across each cut separating entire components.
De Azevedo~\cite[Conjecture~36]{Aze} conjectured that the support
contains three 2-edge-connected spanning subgraphs such that each
half-valued edge belongs to at most two of them. One of the three
would then use at most $\lfloor 2b/3\rfloor$ half-valued edges.
Adding all unit edges would give the cardinality bound of
Theorem~\ref{thm:half}.

For the related problem in which one may buy several copies of an edge,
Carr and Ravi~\cite{CR} proved a $4/3$ bound for half-integral solutions
of the subtour LP. Boyd et al.~\cite{Boyd} gave a polynomial-time
algorithm achieving this bound.
In MAP, even a second copy of a free edge would change which links
we can use to cover a cut.

\paragraph{Organization.}
Section~\ref{sec:overview} explains how we pay for an alternating ear.
We use the matching lemma of Section~\ref{sec:matching} to prepare
two auxiliary graphs in Sections~\ref{sec:quotient} and~\ref{sec:physical}.
Section~\ref{sec:price} proves Theorem~\ref{thm:main}.
Sections~\ref{sec:transfer} and~\ref{sec:half} give independent proofs
of Theorems~\ref{thm:lower} and~\ref{thm:half}, respectively.
Section~\ref{sec:lean} describes the Lean formalization~\cite{LeanMAP},
including the running-time guarantees.

\section{How a matching pays for an ear}\label{sec:overview}

The components of $(V,M)$ are the \emph{blocks} of the input. Each
is a pair or a single vertex. Fix an arbitrary feasible $x$ of~\eqref{LP}
for the analysis and put
\[
 m=|V|-|M|,\qquad L=x(E),\qquad \xi=L-m .
\]
There are $m$ blocks. For each vertex $v$ let $e_v$ be the excess of
the corresponding singleton cut. Then
\[
 e_v=x(\delta_E v)+|\delta_M v|-2\ge 0,
 \qquad \sum_{v\in V}e_v=2L+2|M|-2|V|=2\xi .
\]
In particular $L\ge m$. If $m=1$, the two vertices are joined by a
free edge and we buy one parallel link. Assume from now on that $m\ge2$.

\paragraph{The extra link.}
Contract a starting block to a root $r$. Suppose for the moment that
all remaining blocks are pairs. We grow the set of blocks already
reached by adding \emph{alternating ears}. After contracting the blocks
already reached to $r$, such an ear is a simple cycle through $r$
that traverses each new pair along its free edge. We buy its links
and contract the new pairs into $r$. An ear through $t$ pairs costs
$t+1$ links. The degree bound gives us one unit per pair. How do we
pay for the extra link?

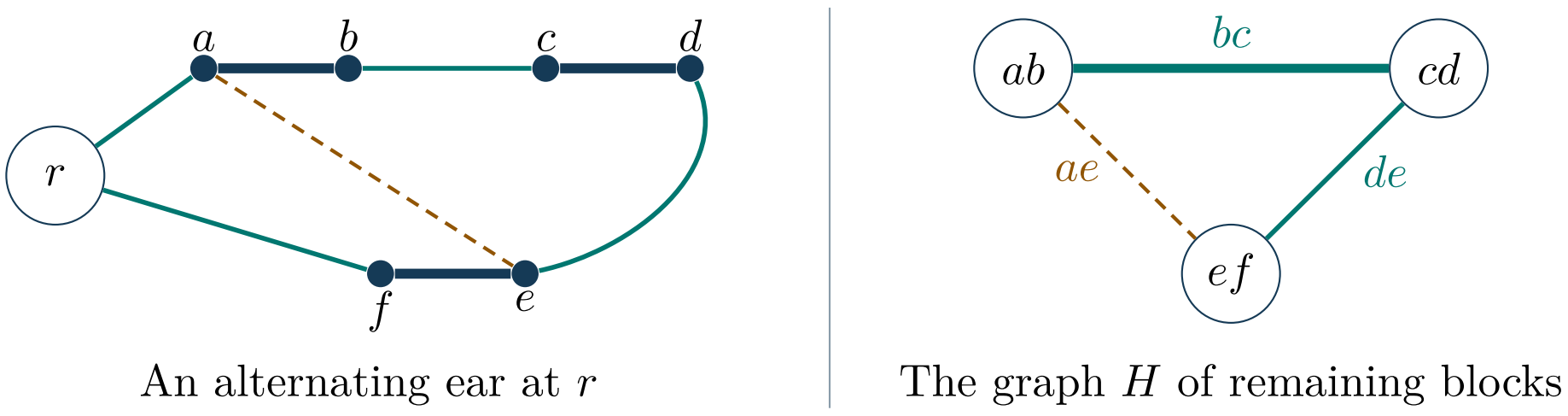
\begin{figure}[htbp]
\centering
\begin{tikzpicture}[x=1cm,y=1cm,font=\small,
 dot/.style={circle,fill=ink,inner sep=2.1pt},
 free/.style={line width=2.2pt,ink},paid/.style={line width=1.05pt,sea},
 block/.style={circle,draw=ink,fill=white,minimum size=7.6mm,inner sep=0pt}]
\node[block] (r) at (0,0) {$r$};
\foreach \x/\y/\i in {1.15/.83/1,3.8/.83/2,2.52/-.76/3}{
 \node[dot] (a\i) at (\x,\y) {};
 \node[dot] (b\i) at (\x+1.12,\y) {};
 \draw[free] (a\i)--(b\i);
}
\draw[paid] (r)--(a1) (b1)--(a2) (b2) to[out=-65,in=12] (b3) (a3)--(r);
\draw[ochre,thick,densely dashed] (a1)--(b3);
\foreach \p/\q in {a1/a,b1/b,a2/c,b2/d} {\node[above] at (\p) {$\q$};}
\node[below] at (a3) {$f$};
\node[below] at (b3) {$e$};
\node at (2.43,-1.62) {An alternating ear at $r$};
\draw[ink!50,thin] (6,-1.8)--(6,1.3);
\node[block] (p) at (7.5,.83) {$ab$};
\node[block] (q) at (10.72,.83) {$cd$};
\node[block] (z) at (9.11,-.76) {$ef$};
\draw[paid] (q)--(z) node[midway,right=2pt] {$de$};
\draw[paid,line width=2pt] (p)--(q) node[midway,above] {$bc$};
\draw[ochre,thick,densely dashed] (p)--(z) node[midway,left=2pt] {$ae$};
\node at (9.11,-1.62) {The graph $H$ of remaining blocks};
\end{tikzpicture}
\caption{The thick dark edges on the left are free. The ear buys
$ra,bc,de,fr$. Each edge of $H$ by itself is a maximum matching,
including the dashed edge. Yet no alternating ear at $r$ can use $ae$.}
\label{fig:ear}
\end{figure}

Ears have been used for MAP since the work of Cheriyan et al.~\cite{CDGKN}.
For minimum strongly connected spanning subgraphs, Vetta~\cite{Vetta}
used a matching lower bound. Our starting point is the construction
of Hajiaghayi and Yun~\cite[Section~4]{HY} for that problem. They use
a bipartite matching on possible tails and heads of arcs to guide
the choice of directed ears. We illustrate the
corresponding idea for MAP in Figure~\ref{fig:ear}.

Let $H$ have the remaining blocks as vertices, adjacent when joined by
a link. Denote by $\nu(H)$ the maximum size of a matching in $H$.
If $H$ has a perfect matching, we have
$|V(H)|-\nu(H)=|V(H)|/2$. This gives us just the additional half
unit per block we can afford. Moreover, deleting vertices never
increases $|V(H)|-\nu(H)$, since each deletion loses at most one
matching edge. It decreases by at least one if some maximum matching
misses a deleted vertex or matches two deleted vertices to each other.
We may use a different maximum matching for every ear.

\paragraph{Prescribing only the ends.}
An edge of $H$ forgets which endpoints the link uses.
In Figure~\ref{fig:ear}, the only links at $r$ are $ra$ and $rf$.
Read from $r$, the two ends of any ear must be $rab$ and $rfe$.
The link $ae$ would therefore meet the wrong end of the pair $ab$.

Call a link from $r$ to a remaining block a \emph{contact}. We will
partition the contacts of one component off $r$ into two nonempty
classes. Two matchings play complementary roles.
\begin{itemize}
\item In the graph of blocks we choose the partition so that
\emph{every} ear joining the classes gives the saving. For instance,
if a maximum matching misses the block of a contact, put that contact
in a class of its own. Otherwise we will use a cut all of whose edges
belong to maximum matchings.
\item In the graph on the individual endpoints we split $r$ according
to the partition. Comparing a perfect matching in this graph with
the free matching gives \emph{one} ear joining the classes.
\end{itemize}
In particular the edge of a maximum matching that pays for an ear
need not correspond to a link we buy.

\paragraph{Two uses of the excess.}
Both arguments require a \emph{factor-critical} graph, one in which
deleting any vertex leaves a perfect matching. We prepare two such
graphs before choosing any ears. In the graph of all blocks we can
afford $\xi+1$ additional representatives, each costing half a unit
in the initial matching bound. In the graph on endpoints, we allow
links at up to $\lfloor\xi\rfloor$ genuine pairs to attach at either
end. Restoring the original endpoints may require one repair per
such pair and one at the root. A singleton can be treated as an
artificial pair without any repair. The resulting bound is
\[
 \underbrace{\tfrac32(m-1)+\tfrac12(\xi+1)}_{\text{ears}}
 +\underbrace{1+\xi}_{\text{repairs}}=\tfrac32 L .
\]
The two preparations and the choice of ears use only the graph.
Thus the same calculation applies simultaneously to every feasible $x$.

\section{Prescribing a matching edge}\label{sec:matching}

We need a cut all of whose edges can be used in a maximum matching,
where the matching may depend on the edge. For example, in a star
we can take the cut of any leaf. Deleting the center leaves several
odd components, each with the same unique neighbor. We use a version
of this observation in which a set of vertices takes the role of the
center.

We recall the Gallai--Edmonds decomposition of a graph $J$~\cite[Theorem~3.2.1]{LP}.
A vertex is \emph{exposable} if some maximum matching misses it.
An edge is \emph{allowed} if some maximum matching contains it.
Let $D_0$ be the exposable vertices, $A$ their neighbors outside
$D_0$, and $C$ the remaining vertices. Write $\DD$ for the components
of $J[D_0]$, identifying each component with its vertex set.
Every member of $\DD$ is factor-critical, and $J[C]$ has a perfect
matching. Every maximum matching matches $A$ to distinct members of
$\DD$, matches $C$ internally, and leaves one exposed vertex in each
member of $\DD$ that receives no matching edge from $A$. In particular,
\[
               |\DD|-|A|=|V(J)|-2\nu(J).
\]
We can compute the decomposition by maximum matching tests, since
$v$ is exposable if and only if $\nu(J-v)=\nu(J)$.
A connected graph in which every vertex is exposable is factor-critical.

\paragraph{Components with few neighbors.}
Suppose that $\DD$ is a family of components of $J-A$, each having a
neighbor in $A$, and that $|\DD|\ge |A|\ge1$. For $B\subseteq A$
let $\DD(B)$ consist of those members of $\DD$ all of whose neighbors
outside the component lie in $B$. Choose an inclusion-minimal nonempty
$F\subseteq A$ with $|\DD(F)|\ge |F|$. Put
\[
             \HH=\DD(F),\qquad f=|F|,\qquad h=|\HH|.
\]
For a family $\mathcal T\subseteq\HH$, let $N(\mathcal T)$ be the set
of its neighbors in $F$. Minimality gives
\begin{equation}\label{eq:hall}
   |N(\mathcal T)|\ge|\mathcal T|+1
   \quad\text{if }\varnothing\ne\mathcal T\subseteq\HH
                       \text{ and }N(\mathcal T)\ne F.
\end{equation}
Indeed, otherwise $N(\mathcal T)$ is a smaller choice for $F$.

To find $F$, start with $B=A$. We can test whether a given set
$B$ contains a nonempty $B'$ with $|\DD(B')|\ge |B'|$.
In the bipartite incidence graph of $\DD(B)$ and $B$, this is
equivalent to some nonempty family on the left having at most as
many neighbors as members. By Hall's theorem this happens precisely
when deleting some vertex of $B$ makes it impossible to match all
left vertices. Here we use that each component has a neighbor.
As long as possible, remove a vertex of $B$ for which the smaller
set still passes the test. The final set is inclusion-minimal,
since any proper subset omits at least one vertex. This uses only
polynomially many matching computations.

\begin{lemma}\label{lem:allowed}
Let $J$ be connected and let $i$ be covered by every maximum
matching of $J$. We can find in polynomial time a set $A$ containing
$i$ and a family $\DD$ of factor-critical components of $J-A$ as
above such that every edge leaving a member of $\HH$ is allowed.
\end{lemma}
\begin{proof}
Apply Gallai--Edmonds to $J-i$. Let $\DD$ be its family of exposable
components and add $i$ to its separator to obtain $A$. Since
$\nu(J-i)=\nu(J)-1$, we have
\[
               |\DD|=|A|+|V(J)|-2\nu(J).
\]
Each member of $\DD$ has a neighbor in $A$ by connectedness.
In any maximum matching of $J$, every vertex of $A$ must be matched
to a distinct member of $\DD$. Otherwise more than $|V(J)|-2\nu(J)$
odd components would receive no matching edge from $A$, each forcing
an exposed vertex.

Choose $F$ and $\HH$ as above. Fix an edge from $a\in F$ to $D\in\HH$.
We claim that $F\setminus\{a\}$ can be matched to distinct members
of $\HH\setminus\{D\}$. In fact, for any nonempty $U\subseteq F\setminus\{a\}$,
at most $|F\setminus U|-1$ members of $\HH$ have no neighbor in $U$,
by minimality of $F$. Even after removing $D$, at least
$h-f+|U|\ge|U|$ neighbors remain. Hall's theorem proves the claim.

Use the prescribed edge and this assignment on $F$. Keep the assignments
of $A\setminus F$ from a maximum matching, since none of them uses
$\HH$. In each assigned component match all vertices except the
endpoint already covered. In every other component of $\DD$ expose
one arbitrary vertex. Factor-criticality permits these choices. Together
with a perfect matching on the remaining Gallai--Edmonds set $C$,
this leaves exactly $|\DD|-|A|$ vertices exposed.
\end{proof}
We will use two features of Lemma~\ref{lem:allowed}. Every member of
$\HH$ avoids $i$, even when $i\notin F$, and all edges leaving these
components go to $F$. In the case $h=f$ the assignment in the proof
is a bijection between $F\setminus\{a\}$ and $\HH\setminus\{D\}$ for
\emph{any} $a\in F$ and $D\in\HH$, adjacent or not.

\section{Expanding the graph of blocks}\label{sec:quotient}

Contract each block of $G$ to a vertex, remove loops, and identify
parallel edges. Denote the resulting simple graph by $Q$. We want
to delete any one vertex of $Q$ and find a perfect matching of the
remaining graph. If this fails, we add vertices as follows.

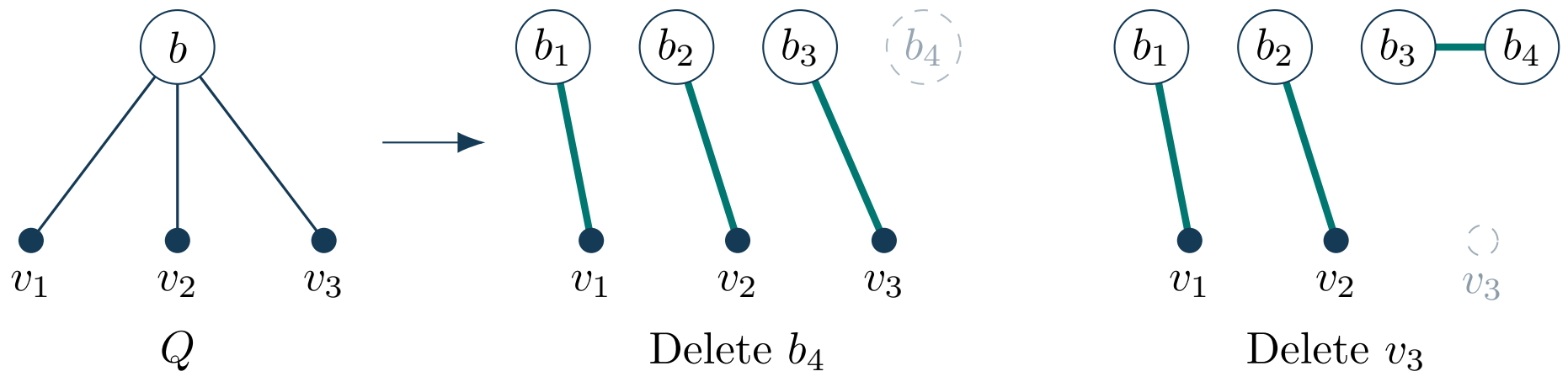
\begin{figure}[htbp]
\centering
\begin{tikzpicture}[x=1cm,y=1cm,font=\small,
 dot/.style={circle,fill=ink,inner sep=2pt},
 hub/.style={circle,draw=ink,fill=white,minimum size=5.8mm,inner sep=0pt},
 take/.style={sea,line width=1.6pt}]
\begin{scope}[xshift=-1mm]
\foreach \x/\i in {0/1,1.15/2,2.3/3}{
 \draw[ink,semithick] (1.15,1.52)--(\x,0);
 \node[dot,label=below:$v_\i$] at (\x,0){};
}
\node[hub] at (1.15,1.52){$b$};
\node at (1.15,-.87) {$Q$};
\end{scope}
\draw[ink,-{Latex[length=2.2mm]}] (2.66,.77)--(3.47,.77);
\foreach \x/\gone/\labeltext in {4.0/0/{Delete $b_4$},8.7/1/{Delete $v_3$}}{
\begin{scope}[xshift=\x cm]
\foreach \i in {1,2,3}{
 \coordinate (v\i) at ({1.15*(\i-1)+.3},0);
}
\foreach \i in {1,...,4}{\coordinate (b\i) at ({.97*(\i-1)},1.52);}
\draw[take] (v1)--(b1) (v2)--(b2);
\ifnum\gone=0
 \draw[take] (v3)--(b3);
 \node[hub,draw=ink!35,text=ink!45,dashed] at (b4) {$b_4$};
\else
 \draw[take] (b3)--(b4);
 \node[draw=ink!40,dashed,circle,inner sep=2.4pt,label={[text=ink!50]below:$v_3$}] at (v3) {};
 \node[hub] at (b4) {$b_4$};
\fi
\foreach \i in {1,2,3}{\node[hub] at (b\i) {$b_\i$};}
\foreach \i in {1,2}{\node[dot,label=below:$v_\i$] at (v\i){};}
\ifnum\gone=0 \node[dot,label=below:$v_3$] at (v3){};\fi
\node at (1.45,-.87) {\labeltext};
\end{scope}}
\end{tikzpicture}
\caption{Here we add three copies of $b$ to obtain an optimal expansion.
After we delete one representative of $b$, each leaf needs a distinct
remaining representative.
If a leaf is deleted, we can match two representatives of $b$ to
each other. The two panels on the right show only the matching edges.}
\label{fig:twins}
\end{figure}

An \emph{expansion} of $Q$ replaces each vertex by a nonempty clique
of \emph{representatives}. Two distinct cliques are joined completely
if their original vertices are adjacent, and have no edges between
them otherwise. We call the additional representatives \emph{copies}.
Thus adding a copy amounts to adding a true twin.
Figure~\ref{fig:twins} gives an example.

An \emph{ear decomposition} rooted at $r$ starts with $r$ alone
and adds paths with old endpoints and distinct new internal
vertices until all vertices are present. The endpoints may coincide.
The length of an ear is its number of edges. We double every adjacency
of $Q$ so that a closed ear of length two is permitted. Unused edges
can be appended as ears of length one.

\begin{theorem}\label{thm:copies}
Given a connected simple graph $Q$, a deterministic polynomial-time
algorithm computes a factor-critical expansion, its projection onto
$Q$, and the minimum possible number $Z$ of copies. For every choice
of $r\in V(Q)$, this number equals the minimum number of even ears
in an ear decomposition of the doubled graph starting at $r$.
Moreover, for every nonnegative weighting $w$ of the edges of $Q$
such that each nontrivial cut has weight at least two,
\[
              Z\le\min\{|V(Q)|-1,\ w(E(Q))-|V(Q)|+1\}.
\]
\end{theorem}

For MAP we only need the bound on $Z$. Indeed, let $w$ be the sum of
the $x$-values of the links realizing each adjacency of $Q$. Every
cut of $Q$ lifts to a cut crossing no free edge in $G$. Consequently,
the expansion $K$ computed by Theorem~\ref{thm:copies} satisfies
\begin{equation}\label{eq:copies}
                  Z\le L-m+1=\xi+1 .
\end{equation}
We keep $K$ fixed throughout the algorithm.

The bound also follows by adding a copy on each even ear, using
Frank's algorithm~\cite{Frank} for minimizing the number of even ears
and the LP bound of Cheriyan, Seb\H{o}, and Szigeti~\cite{CSS}.
See Seb\H{o} and Vygen~\cite[Theorems~7 and~19]{SV} for both statements.
We give the matching argument used in the formalization.

For a 2-edge-connected graph, the minimum number of even ears also
equals the minimum number of edges one must contract~\cite{Frank}
or subdivide~\cite[Lemma~1.1]{Szigeti} to obtain a factor-critical
graph. Lam and Trung~\cite{LT} and Morales and Nguyen Thi Dung~\cite{MD}
relate ear decompositions to factor-critical replications in which
the representatives of each original vertex form an independent set.
The clique edges in our expansion allow us to treat bipartite graphs
such as the star in Figure~\ref{fig:twins}.

\begin{proof}[Proof of Theorem~\ref{thm:copies}]
We first prove the expansion and cost claims by induction on $|V(Q)|$.
If $Q$ is factor-critical, return $Q$. The cost bound follows by
summing singleton cuts when $|V(Q)|\ge2$ and holds with equality
for the one-vertex graph. Otherwise some vertex is covered by every
maximum matching, by Gallai--Edmonds. Apply Lemma~\ref{lem:allowed}
to this vertex and put
\[
      X=F\cup\bigcup_{D\in\HH}D,\qquad
      c=h-f+1,\qquad h=|\HH|,\quad f=|F|.
\]
We will spend exactly $c$ copies on $X$ and contract $X$ to a single
vertex. No vertex in one of the $h$ odd components can be matched
outside $X$. This contraction is related to Frank's strong
ends~\cite{Frank}. See also Szigeti~\cite[Section~1]{Szigeti} and
Schrijver~\cite[Section~29.11d, (29.86)--(29.88)]{Schrijver}.

\paragraph{Expanding $X$.}
Add $c$ copies of any one vertex $b\in F$ to $Q[X]$. Call the
resulting graph $J$. There are now $h+1$ representatives of $F$.
If one of them is deleted, match the $h$ remaining representatives
bijectively to the $h$ components of $\HH$. If a vertex in a component
$D$ is deleted, first match two representatives of $b$ to each other.
Match the remaining $h-1$ representatives bijectively to $\HH\setminus\{D\}$.

To see that both assignments exist, apply Hall's theorem on the
component side. A nonempty subfamily whose original neighborhood is
all of $F$ sees all available representatives. Otherwise it had at
least one more neighbor than its size by~\eqref{eq:hall}. In either
case we have lost at most one \emph{distinct original} neighbor.
This proves Hall's condition. Each component now has exactly one
vertex deleted or matched externally, so factor-criticality of the
components completes the matching. Thus $J$ is factor-critical.

\paragraph{Paying for the copies.}
All edges leaving a member of $\HH$ go to $F$. Hence
\[
 w(E(Q[X]))\ \ge\
 \frac12\sum_{D\in\HH}
  \left(\sum_{v\in D}w(\delta v)+w(\delta D)\right)
 \ \ge\ \sum_{D\in\HH}(|D|+1)=|X|+c-1 .
\]
In the first sum each edge inside a component occurs twice, as does
each edge from that component to $F$. Contract $X$, discarding loops
and summing weights on parallel edges. Every cut of $Q/X$ lifts to
one of $Q$. By induction the expansion of $Q/X$ uses $d$ copies with
\[
 d\le w(E(Q))- (|X|+c-1)-(|V(Q)|-|X|+1)+1
   =w(E(Q))-|V(Q)|+1-c .
\]
Also $d\le |V(Q)|-|X|$ and $c\le h\le |X|-1$.

\paragraph{Undoing the contraction.}
Let $K'$ be the expansion of $Q/X$ returned by the recursion.
Choose a representative $r'$ of the contracted vertex and a perfect
matching $N$ of $K'-r'$. Replace $r'$ by $J$. Keep all representatives
of vertices outside $X$. To each other representative of the contracted
vertex assign a new original in $X$ as follows. If its mate in $N$
represents a vertex outside $X$, take a neighbor of that vertex in $X$.
If two such representatives are matched to one another, assign both
to the same vertex in $X$. This gives an expansion of $Q$ with $c+d$
copies, and every edge of $N$ survives.

Call an edge of $K'$ lost if it was incident with $r'$ or if its
endpoints are no longer adjacent. Each endpoint of a lost edge other
than $r'$ has a neighbor in $J$. For a reassigned representative
this follows from the clique on representatives of the same original.
For an outside vertex it follows from the definition of contraction.

To expose a vertex in $J$, use $N$ and match the rest of $J$ internally.
To expose a vertex $v$ outside $J$, compare $N$ with a perfect matching
of $K'-v$. On their alternating path from $r'$ to $v$ take the last
lost edge $xy$ in this order. Such an edge exists since the path
starts at $r'$. It is outside $N$, so the surviving suffix from $y$
to $v$ starts and ends with edges of $N$. Prepend $ay$ for a neighbor
$a\in J$ of $y$, flip the resulting path in $N$, and match $J-a$
internally. This exposes just $v$.

\paragraph{Why $c$ copies are necessary.}
Consider any factor-critical expansion of $Q$. Let $p$ be the number
of extra copies over $F$ and $q$ the number over $X\setminus F$.
At least $h-q$ of the odd components in $\HH$ have no copies.
When we expose a representative of $F$, each of these components
needs a distinct representative of $F$ as a mate. Since only
representatives of $F$ can be matched outside $X$, the number of
matching edges leaving the representatives of $X$ is at most
\[
                 f+p-1-(h-q)=p+q-c .
\]
In particular $p+q\ge c$. When we expose a vertex outside the
representatives of $X$, the corresponding bound is $p+q-c+1$.

Replace all representatives of $X$ by a clique of $p+q-c+1$ vertices
representing the contracted vertex of $Q/X$. To expose a vertex of
the new clique use the first matching above. To expose an outside
vertex use the second matching for that vertex. Keep the matching
edges outside the clique and redirect the crossing edges to distinct
available clique vertices. The unused clique vertices can be paired
internally by parity, since $|X|+c$ is odd and the replacement
therefore preserves the parity of the order. The resulting expansion
of $Q/X$ is factor-critical and has $c$ fewer copies. Induction now
proves optimality. Each contraction reduces the number of vertices
and all choices use polynomially many matching and graph operations.

\paragraph{The relation to even ears.}
We use Lov\'asz's characterization of factor-critical graphs by odd
ear decompositions~\cite{Lovasz}. We include the argument to keep
track of the root and the copies.

Take any ear decomposition of the doubled graph rooted at $r$.
Omit the ears of length one, which introduce no vertices.
On each even ear, replace one new
internal vertex $v$ by two consecutive representatives of $v$.
A closed ear of length two becomes a triangle. Later ears still attach
to the original vertices. We obtain only odd ears in the expansion.
Adding an odd ear preserves factor-criticality. After deletion of an
old vertex, pair the new vertices consecutively. After deletion of an
internal vertex, exactly one remaining segment has an odd number of new
vertices. Match that segment using its old end, the other internally,
and the old graph without the end just used. This also works for
coincident ends. Thus $Z$ is at most the number of even ears.

Conversely, start in an optimal expansion at a representative $u$ of
$r$ and fix a matching missing only $u$. We can grow odd ears whose
internal vertices are paired by this matching. Indeed, take an edge
$ay$ from an old vertex $a$ to a new vertex $y$. Such an edge exists
until we have covered the connected expansion. Comparison with a
matching missing only $y$ gives an alternating path from $u$ to $y$.
The old set is closed under the fixed matching. Therefore the suffix
from the last old vertex starts outside the matching and ends in it.
Appending $ya$ gives the desired odd ear.

Project each ear in turn to a sequence of vertices of $Q$.
Consecutive entries are equal or adjacent. For a sequence with old
endpoints and $t$ internal entries we can introduce all its new vertices
by ears for which the number of new vertices plus the number of even
ears is at most $g(t)=2\lceil t/2\rceil$.
To see this, split at any old internal vertex. If a new vertex occurs
twice, remove the closed subsequence between those occurrences,
retaining one occurrence. Process the shortened sequence first and
then the removed part, whose base is now old. In both operations the
two internal lengths $i,j$ satisfy $i+j+1=t$, so $g(i)+g(j)\le g(t)$.
Discard sequences with no interior. Each remaining unsplit sequence
is an ear with distinct new internal vertices, contributing exactly
$g(t)$ for its own internal length $t$. Every edge of such an ear has
a new endpoint, so its adjacency was unused earlier. Only a closed
ear of length two uses the same adjacency twice.

Each original odd ear had even internal length. Summing the bounds,
if the projected decomposition has $\varphi$ even ears, we obtain
\[
              |V(Q)|-1+\varphi\le |V(Q)|+Z-1 .
\]
Hence $\varphi\le Z$, proving the equality for every starting vertex.
\end{proof}

\section{Choosing the endpoints of links}\label{sec:physical}

We now return to the individual vertices. We represent each singleton
block by two artificial endpoints joined by a free edge. A pair is
\emph{flexible} if every link leaving it can use either endpoint.
The artificial pairs are flexible from the start. We may also make
genuine pairs flexible. Keep all realizations of a link under its
original label. For instance, a link between two flexible pairs has
four realizations, of which we may buy at most one. An auxiliary
matching may use several realizations of one label. The ear extracted
from it will use each label at most once.

Contract an initial block to the root $r$. We call the contracted
blocks \emph{active}. In the resulting \emph{endpoint graph} keep
the free edges of the inactive pairs and the realizations of all links
between different blocks, discarding loops at $r$. Links parallel to
a free edge play no role in this graph. We retain them in the input
for the analysis and for repairs. The remaining free edges form a
matching $M_r$ missing only $r$. Making a pair flexible changes no
adjacency between blocks and thus has no effect on $K$.

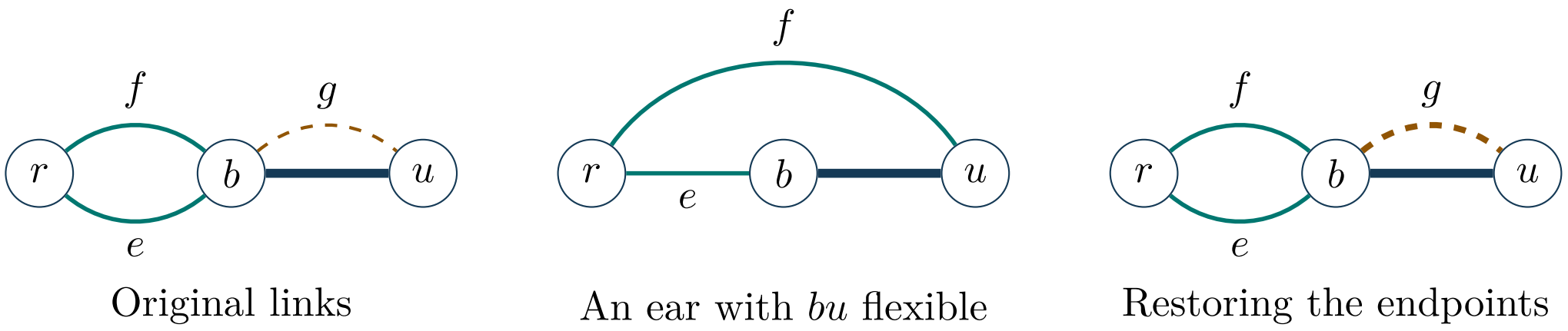
\begin{figure}[htbp]
\centering
\begin{tikzpicture}[x=1cm,y=1cm,font=\small,
 v/.style={circle,draw=ink,fill=white,inner sep=0pt,minimum size=5.8mm},
 l/.style={draw=sea,line width=1.05pt}, m/.style={draw=ink,line width=2.2pt},
 repair/.style={draw=ochre,thick,dashed}]
\foreach \offset/\i/\titletext in {0/1/{Original links},4.75/2/{An ear with $bu$ flexible},9.5/3/{Restoring the endpoints}}{
\begin{scope}[xshift=\offset cm]
\node[v] (r) at (0,0) {$r$};
\node[v] (b) at (1.65,0) {$b$};
\node[v] (u) at (3.3,0) {$u$};
\draw[m] (b)--(u);
\ifnum\i=2
 \draw[l] (r)--(b) node[midway,below] {$e$};
 \draw[l] (r) to[out=55,in=125] node[midway,above] {$f$} (u);
\else
 \draw[l] (r) to[bend right=40] node[midway,below] {$e$} (b);
 \draw[l] (r) to[bend left=40] node[midway,above] {$f$} (b);
 \ifnum\i=1
 \draw[repair] (b) to[bend left=40] node[midway,above] {$g$} (u);
 \else
 \draw[repair,line width=1.5pt] (b) to[bend left=40] node[midway,above] {$g$} (u);
 \fi
\fi
\node at (1.65,-1.14) {\titletext};
\end{scope}}
\end{tikzpicture}
\caption{The root $r$ is a singleton. Both $e$ and $f$ meet $b$. We use $f$ at $u$ to obtain
an alternating ear. When $f$ returns to $b$, the free edge $bu$ is
a bridge. The dashed link $g$ repairs it. Here all three links are
necessary, and the singleton excess at $b$ is two.}
\label{fig:repair}
\end{figure}

Figure~\ref{fig:repair} shows why allowing a choice of endpoint helps
and why it may cost us one additional link. We next show that we can
afford to make sufficiently many pairs flexible.

\begin{lemma}[Flexibility]\label{lem:flex}
For any initial root block, one can make the endpoint graph
factor-critical by making at most $\lfloor\xi\rfloor$ genuine pairs
flexible. The choices use only the endpoint graph and $M_r$ and can be
made in polynomial time.
\end{lemma}
\begin{proof}
Each time the endpoint graph fails to be factor-critical we find
a set $F$ of original vertices with $\sum_{v\in F}e_v\ge2$.
Making one pair flexible will make \emph{every} vertex of $F$
exposable. No subsequent iteration will charge these vertices again.

Fix the initial root $r$. Consider the current endpoint graph and
its Gallai--Edmonds decomposition. If it is not factor-critical,
its separator $A$ is nonempty by connectedness. Since $M_r$ misses
only $r$, there are $|A|+1$ components of exposable vertices.
Let $\DD$ consist of all of them except the one containing $r$.
The matching $M_r$ assigns $A$ bijectively to $\DD$. No vertex of
$A$ belongs to a flexible pair. Indeed its mate under $M_r$ is
exposable, and swapping the ends of a flexible pair preserves the
graph. Every flexible pair therefore lies entirely in one component
after deleting $A$.

\paragraph{Charging the separator.}
Choose $F$ and $\HH=\DD(F)$ as in Section~\ref{sec:matching}.
Every member of $\HH$ is assigned to a vertex of $F$, so
$|\HH|\le |F|$. The reverse inequality holds by construction.
Put $W=F\cup\bigcup_{D\in\HH}D$. Each member of $\HH$ has one
vertex matched by $M_r$ to $F$ and the remaining vertices matched
internally. Thus $W$ consists of whole pairs.

Consider the $|F|$ component cuts of $\HH$ and the cut of $W$.
They are pairwise edge-disjoint, and all their edges are incident
with $F$. Indeed, all edges leaving a member of $\HH$ go to $F$,
and all edges leaving $W$ have their inner endpoint in $F$.
The shores avoid $r$ and keep each flexible pair together.
They therefore define nontrivial cuts in the input. All realizations
of the same label agree on whether they cross any one of these cuts.
An omitted link parallel to a free edge crosses precisely the cuts
crossed by that edge. Hence disjointness and incidence with $F$
also hold in the input. Counting the original incidences at $F$,
with weight one for each free edge and weight $x_e$ for each link $e$, gives
\[
           2|F|+\sum_{v\in F} e_v\ \ge\ 2|\HH|+2,
           \qquad\text{so}\qquad \sum_{v\in F} e_v\ge2 .
\]

\paragraph{Finding a pair.}
There is a link $bz$ with $b\in F$ and $z$ in a component of
exposable vertices outside $\HH$, possibly the one containing $r$.
Indeed take a maximum matching missing a vertex in a member of $\HH$.
Only $|F|-1$ members of $\HH$ remain available for the $|F|$ vertices
of $F$, so some $b$ is matched outside $\HH$. Its mate $u$ under
$M_r$ lies in a member $D_u$ of $\HH$, so $bz$ is a link. Make $bu$
flexible. We may now use $uz$.

\paragraph{Why a vertex is charged only once.}
Take an old maximum matching missing $z$. It matches every member
of $\HH$ to $F$, so its restriction outside $W$ misses only $z$.
Keep this restriction, match $z$ to $u$, and match $D_u-u$ internally.
For any $a\in F$, the Hall argument at the end of Section~\ref{sec:matching}
matches $F\setminus\{a\}$ bijectively to $\HH\setminus\{D_u\}$.
Factor-criticality completes the matching leaving only $a$ exposed.

Thus a suitable pair exists. The algorithm can simply try the genuine
inflexible pairs in order and take the first whose change makes all
vertices of $F$ exposable. They remain exposable under subsequent
edge additions, since $M_r$ already has maximum possible size on this
odd number of vertices. The sets $F$ charged in different iterations
are disjoint. Their number is at most $\sum_{v\in V}e_v/2=\xi$,
and each iteration makes at least one new vertex exposable.
\end{proof}

\section{Choosing and paying for an ear}\label{sec:price}

The graphs from Sections~\ref{sec:quotient} and~\ref{sec:physical}
are now factor-critical. We keep the expanded block graph $K$ fixed
and contract each new ear into the root of the endpoint graph.
Section~\ref{sec:partition} shows how to prescribe two classes of
contacts. Section~\ref{sec:partpay} chooses them so that every ear
joining the classes pays for itself. Section~\ref{sec:assemble} puts
the two steps together.

\subsection{Which contacts can an ear use?}\label{sec:partition}

Contraction of any further whole pairs into $r$ preserves
factor-criticality of the endpoint graph. Indeed, a vertex $v\ne r$
can be exposed precisely when a simple path from $r$ to $v$ alternates
between links and edges of $M_r$ and ends with an edge of $M_r$.
For one implication compare $M_r$ with a matching missing only $v$,
and for the other flip the path. After a contraction keep the suffix
from the last visit to the enlarged root. The suffix starts with a
link because no edge of the free matching leaves the contracted set.
The remaining free matching still exposes the root.

Fix a component of the endpoint graph minus $r$. A \emph{contact} of
this component is an original link label joining a block in it to an
active block. The cut of the union of its original blocks crosses
no free edge, and every crossing link goes to an active block.
By feasibility of the input there are at least two distinct contact labels, regardless
of the number of realizations of each. An \emph{alternating ear} is a
simple cycle through $r$ that traverses each pair it visits along its
free edge and uses two distinct contact labels. We next show that we can
separate the two contacts by any prescribed bipartition.

\begin{lemma}[Prescribing contact classes]\label{lem:ear}
Suppose the endpoint graph is factor-critical. For any partition of
the contacts of one component off $r$ into two nonempty classes,
an alternating ear with one contact in each class can be found in
polynomial time.
\end{lemma}
\begin{proof}
Split $r$ into $s,t$ in the whole endpoint graph. Send all realizations
of each contact to the terminal of its class and all contacts of other
components to $s$. The split graph is connected, since the chosen
component meets both terminals.

For each vertex there is a matching that misses it and just one other vertex.
The free matching misses $s,t$. For any other vertex $v$, lift a
matching missing only $v$ before the split. Its edge at $r$ covers
just one terminal after the split. If there were no perfect matching, all these
matchings would be maximum by parity. Every vertex would be exposable,
so Gallai--Edmonds and connectedness would make the split graph
factor-critical, contrary to its even order.%
\footnote{The perfect matching also follows from Szigeti's proof of
Lemma~1.1~\cite{Szigeti}. Adding $st$ makes the split graph
2-edge-connected, since cuts that do not separate $s,t$ lift to the
factor-critical endpoint graph. Contracting $st$ recovers that graph,
so by Szigeti's argument subdividing $st$ gives a factor-critical
graph. Delete the subdivision vertex.}

Find a perfect matching. Its symmetric difference with the free matching
contains an alternating $s$--$t$ path. Its interior lies in the chosen
component, the only one adjacent to $t$. Identifying the terminals
gives the ear. The contacts have distinct labels by construction.
No internal label repeats, since it joins a fixed pair of blocks and
each visited block occurs only once.
\end{proof}

\subsection{Which partition pays for the ear?}\label{sec:partpay}

Let $n$ count the inactive blocks, and let $H$ be the subgraph of $K$
induced by all their representatives. Use the potential
\[
             \Phi=n+|V(H)|-\nu(H).
\]
An ear through $t$ inactive blocks removes from $H$ the union $U$ of
their cliques. If a maximum matching of $H$ misses a vertex in $U$ or
has an edge inside $U$, at most $|U|-1$ of its edges are lost. Thus
\begin{equation}\label{eq:payment}
 \nu(H)-\nu(H-U)\le |U|-1,\qquad
 \Phi_{\rm before}-\Phi_{\rm after}\ge t+1 .
\end{equation}
The second inequality pays for every link of the ear. The difficulty
is that Lemma~\ref{lem:ear} allows us to prescribe two classes of
contacts, whereas the matching saving concerns the set of blocks
\emph{inside} the ear.

\begin{lemma}[Choosing the partition]\label{lem:choice}
Suppose $K$ and the endpoint graph are factor-critical,
$H$ is nonempty, and every component off the root has at least two
contact labels. In polynomial time one can choose a component off the root
and a partition of its contacts into two nonempty classes such that
every alternating ear joining the classes satisfies~\eqref{eq:payment}.
\end{lemma}
\begin{proof}
Choose a component $J$ of $H$. Its blocks form one component off $r$
in the endpoint graph, since the free edges connect the endpoints of
each pair. An inactive block has a contact precisely when its clique has a neighbor
in $K$ among the active cliques. Take a representative $i$ of any
such block in $J$. A maximum matching of $J$ extends to a maximum
matching of $H$ by using maximum matchings in the other components.

If $i$ is exposable in $J$, put one of its block's contacts in a
class by itself. Any ear using this contact removes $i$. Use a maximum
matching missing $i$ in~\eqref{eq:payment}.

Otherwise apply Lemma~\ref{lem:allowed} to $J,i$. Each member of $\HH$
is odd, avoids $i\in A$, and has all its external neighbors in $J$ in $F$.
At least one member $D$ has a neighbor in an active clique. Indeed,
otherwise the members of $\HH$ persist as odd components of
$K-F$. Since $|\HH|\ge |F|$, deleting one vertex of $F$ from $K$ leaves too few
vertices of $F$ for a perfect matching. Here we use factor-criticality
of the \emph{fixed} graph $K$, even though $H$ can have large matching
deficiency.

Assign each contact a representative of its inactive block, independently
for different labels. We can choose representatives on both sides of $D$.
Indeed, $i$ and some $j\in D$ represent blocks with contacts. If the blocks differ, use $i$ and $j$ for one contact each.
If the blocks coincide, reserve one contact of this block. Assign any
other contact first, then use $i$ or $j$ on the opposite side for the
reserved contact.

Classify the contacts by side. For an ear joining the classes the union
$U$ of the visited cliques induces a connected subgraph of $J$, since
consecutive blocks are adjacent. It meets both sides of $D$, so it
contains an edge leaving $D$. This edge is allowed by
Lemma~\ref{lem:allowed}, proving~\eqref{eq:payment}.
\end{proof}

\subsection{The algorithm and its cost}\label{sec:assemble}

\paragraph{Finding the two contacts.}
The partition is useful in the proof. In the algorithm it is simpler
to try ordered pairs of distinct contact labels $e,f$. For each pair,
split $r$ into $s,t$, keeping only the realizations of $e$ at $s$ and
of $f$ at $t$. If this graph has a perfect matching, use one such
matching to obtain an alternating ear as in Lemma~\ref{lem:ear}.
Compute the potential drop for this ear and accept the first one
satisfying~\eqref{eq:payment}.

Why is one perfect matching per pair enough? Consider the partition
given by Lemma~\ref{lem:choice} and a perfect matching of the split
graph in Lemma~\ref{lem:ear}. Let $e,f$ be the labels it uses at the
terminals. The matching survives when all other contacts are removed.
Moreover, \emph{every} perfect matching in this restricted graph gives
an ear joining the two classes. Thus this pair passes the test
regardless of which perfect matching we find.

\begin{proof}[Proof of Theorem~\ref{thm:main}]
The case $m=1$ was settled in Section~\ref{sec:overview}. For $m\ge2$
we proceed as follows, using the input order to break ties.
\begin{enumerate}
\item\label{step:prepare} Choose an initial root block. Construct the expansion $K$ by
Theorem~\ref{thm:copies} and prepare the endpoint graph by
Lemma~\ref{lem:flex}.
\item\label{step:ears} While there are inactive blocks, find an ear by the pair search
above. Buy its links and contract the new pairs into the root. Delete
all their representatives from $H$, keeping $K$ unchanged.
\item\label{step:repair} Restore the original endpoints of all purchased links. Scan the
free edge of the initial block, if present, and those of the genuine
pairs made flexible. Whenever the edge being scanned is a bridge,
buy an unused link across its bridge cut.
\end{enumerate}

\paragraph{Cost of the ears.}
Step~\ref{step:prepare} buys no links. Each link we buy becomes
internal to the new active set and cannot be used again. By~\eqref{eq:payment}, the total cost of Step~\ref{step:ears} is at most
the initial potential. Deleting one root representative from $K$
leaves a graph with a perfect matching. Deleting the remaining root
representatives cannot increase the number of vertices minus the
maximum matching size. Thus~\eqref{eq:copies} gives
\begin{equation}\label{eq:earcost}
 \Phi_{\rm initial}\le m-1+\frac{m+Z-1}{2}
    =\tfrac32(m-1)+\tfrac12 Z\le\tfrac32m-1+\tfrac12\xi .
\end{equation}

\paragraph{Feasibility and cost of repairs.}
Consider a nontrivial cut of the original graph that splits neither
the initial block nor any flexible pair. Take the first ear to reach
the side opposite the initial block. All previously active vertices
are on the side of the initial block. Hence the ear starts and ends
on that side and crosses the cut at least twice. An artificial free
edge cannot cross. The two crossings are distinct original edges,
and restoring the original incidences preserves both crossings since
the endpoints of each flexible pair lie on the same side.

Every other cut contains the free edge of the initial block or of
a genuine flexible pair. Thus the purchased graph is connected, and
only the free edges scanned in Step~\ref{step:repair} can be bridges. Feasibility
of the input supplies an unused link across every bridge cut.
Adding it eliminates the bridge and creates no new one. One scan
therefore suffices. By Lemma~\ref{lem:flex}, at most $1+\xi$ repairs
are needed. Adding this to~\eqref{eq:earcost}, we obtain
\[
 |P|\le \tfrac32m-1+\tfrac12\xi+1+\xi
       =\tfrac32(m+\xi)=\tfrac32 x(E).
\]

\paragraph{Running time.}
Each iteration absorbs at least one new block. There are at most $2m$
vertices in either auxiliary graph, even with the root split, and at
most four realizations of an original link in the endpoint graph.
Each of the at most $|E|^2$ trials per iteration requires only a
constant number of matching computations and polynomial work to
recover the path and its original labels. Computing the initial graphs
and repairing bridges take polynomial time as well. All choices can be
made deterministically, independently of $x$.
\end{proof}

\section{An integrality gap of at least \texorpdfstring{$42/31$}{42/31}}\label{sec:transfer}

The tree augmentation example of Cheriyan, Karloff, Khandekar, and
K\"onemann~\cite[Section~2]{CKKK} has a limiting ratio of $3/2$.
To turn the free tree into a matching, we replace each vertex of
degree three by a paid triangle, one corner per incident free edge.
A paid link arriving at a corner can supply the unit of paid incidence
required by its singleton cut. We arrange that a larger cut still
requires this unit from the triangle itself.

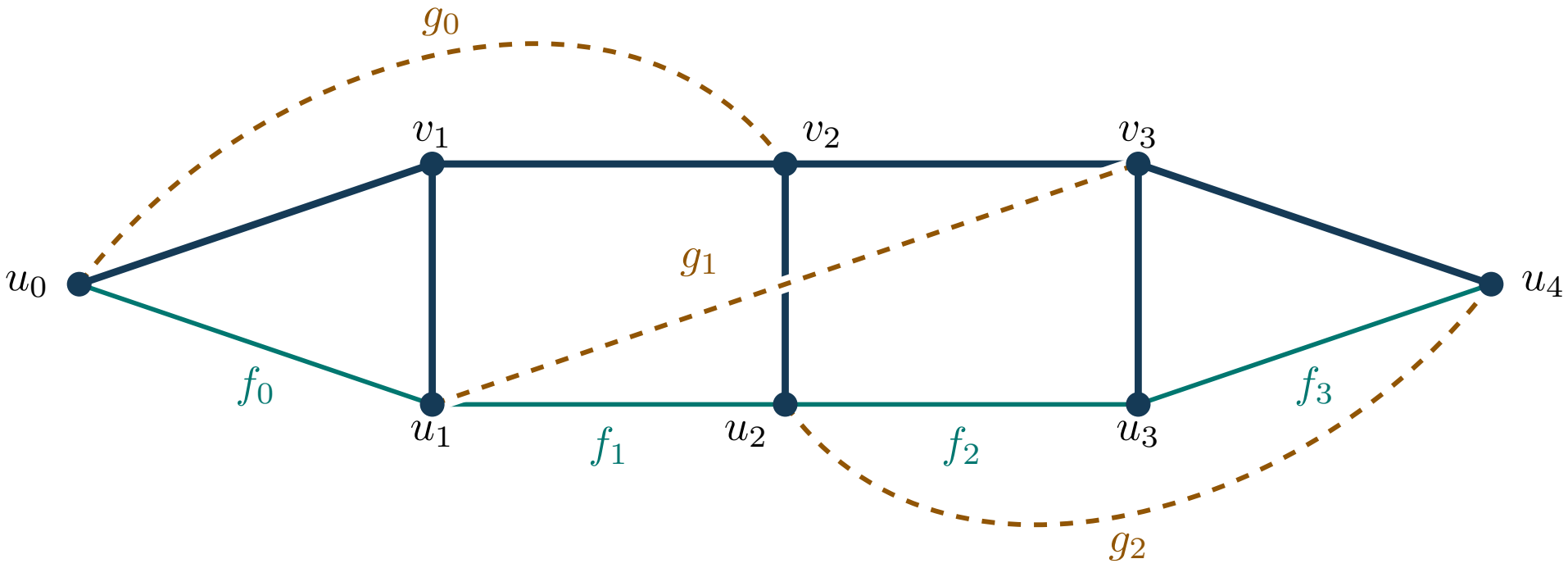
\begin{figure}[htbp]
\centering
\begin{tikzpicture}[x=1cm,y=1cm,font=\small,
 dot/.style={circle,fill=ink,inner sep=2pt},
 free/.style={ink,line width=1.65pt},
 short/.style={sea,line width=1.05pt},
 long/.style={ochre,dashed,line width=1.1pt}]
\coordinate (u0) at (0,0.97);
\coordinate (u4) at (11.4,0.97);
\foreach \i in {1,2,3}{
 \coordinate (v\i) at ({2.85*\i},1.94);
 \coordinate (u\i) at ({2.85*\i},0);
 \draw[free] (v\i)--(u\i);
}
\draw[free] (u0)--(v1)--(v2)--(v3)--(u4);
\foreach \i/\j in {0/1,1/2,2/3,3/4}
 \draw[short] (u\i)--(u\j) node[midway,below=1pt] {$f_\i$};
\draw[long] (u0) to[out=53,in=126] node[above,pos=.51] {$g_0$} (v2);
\draw[long,preaction={draw=white,line width=3.8pt,solid}]
 (u1)--(v3) node[above left=1pt,pos=.44] {$g_1$};
\draw[long] (u2) to[out=-54,in=-127] node[below,pos=.49] {$g_2$} (u4);
\foreach \i in {1,2,3}{
 \node[dot] at (v\i){};
 \node[dot] at (u\i){};
}
\node[above] at (v1){$v_1$};
\node[above right] at (v2){$v_2$};
\node[above] at (v3){$v_3$};
\node[below] at (u1){$u_1$};
\node[below left] at (u2){$u_2$};
\node[below] at (u3){$u_3$};
\node[dot,label=left:$u_0$] at (u0){};
\node[dot,label=right:$u_4$] at (u4){};
\end{tikzpicture}
\caption{The caterpillar for $k=3$. The thick edges form the free tree.
Deleting $u_2v_2$ gives $f_1+f_2+g_2\ge1$. Deleting $v_2v_3$ gives
$g_1+f_2+g_2\ge1$. The last dashed link $g_2$ already ends at a leaf.}
\label{fig:cat}
\end{figure}

\paragraph{The underlying tree.}
For $k\ge2$ start with the free path $v_0,\ldots,v_{k+1}$ and attach a
leaf $u_i$ at $v_i$ for $1\le i\le k$.
Write $u_0=v_0$ and $u_{k+1}=v_{k+1}$. The paid links are
\[
   f_i=u_i u_{i+1}\quad(0\le i\le k),\qquad
   g_i=u_i v_{i+2}\quad(0\le i<k).
\]
Figure~\ref{fig:cat} shows the instance for $k=3$.

We also write these symbols for the corresponding link values,
setting $f_{-1}=g_{-1}=g_k=0$. Put $p_i=f_i+g_i$.
The free edges all have unit capacity. The only cut conditions
not automatic are obtained by deleting one free edge.
The leaf cuts and the cuts across $v_i v_{i+1}$ give exactly
\begin{equation}\label{eq:caterpillar}
  f_{i-1}+p_i\ge1,\qquad
  g_{i-1}+p_i\ge1 \qquad(0\le i\le k).
\end{equation}
The cut isolating $u_{k+1}$ repeats the last backbone cut.

\begin{lemma}\label{lem:cat}
The integral optimum on the tree is $k+1$~\cite[Proposition~1]{CKKK}.
The unique fractional optimum is
\[
    p_i^*=\frac{2+(-1/2)^i}3,\qquad
    f_i^*=g_i^*=p_i^*/2\quad(i<k),\qquad f_k^*=p_k^*.
\]
\end{lemma}
\begin{proof}
In an integral solution each zero $p_i$ has a predecessor $p_{i-1}=2$.
Pairing these terms gives $\sum_{i=0}^k p_i\ge k+1$, attained by
taking all $f_i$.

Average the two rows of~\eqref{eq:caterpillar} at each index to get
$p_i+p_{i-1}/2\ge1$, with $p_{-1}=0$. Equality throughout gives
$p_i^*=1-p_{i-1}^*/2$ starting from $p_{-1}^*=0$, and hence the
stated formula. Splitting $p_i^*$ equally for $i<k$ makes both
original rows tight. To certify optimality, use the same sequence
in reverse as multipliers. Since $p_j^*+p_{j-1}^*/2=1$,
\[
 \sum_{i=0}^k p_i
 =\sum_{i=0}^k p^*_{k-i}(p_i+p_{i-1}/2)
 \ge \sum_{i=0}^k p_i^* .
\]
All multipliers are positive. Equality forces both original rows
tight at every index and hence $f_i=g_i$ for each $i<k$.
\end{proof}

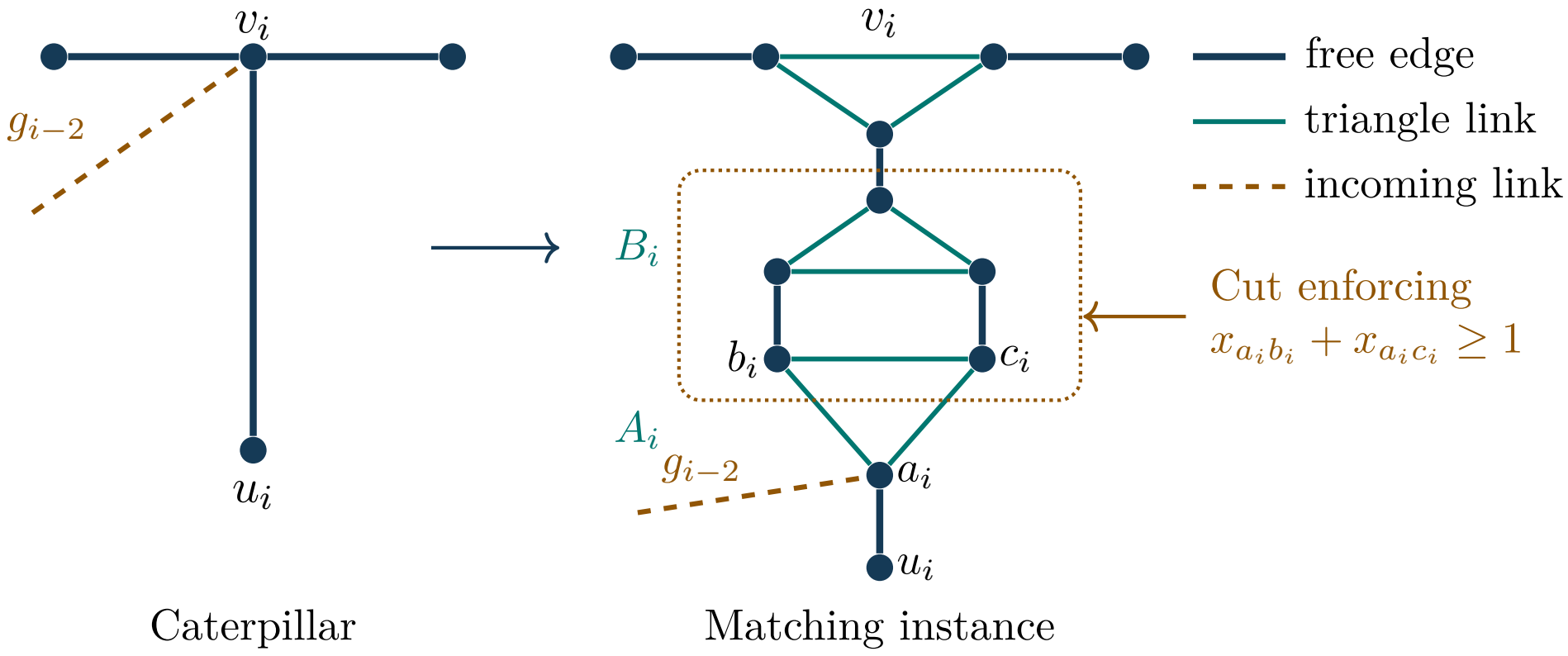
\begin{figure}[htbp]
\centering
\begin{tikzpicture}[x=1.14cm,y=1cm,
 dot/.style={circle,fill=ink,inner sep=2.15pt},
 f/.style={ink,line width=1.6pt},h/.style={sea,line width=1.1pt},
 inc/.style={ochre,line width=1.15pt,dashed}]
\foreach \x/\q in {0/l,1.4/v,2.8/r}{
 \node[dot] (\q) at (\x,0) {};}
\node[dot,label=below:$u_i$] (u) at (1.4,-3.15) {};
\draw[f] (l)--(v)--(r) (v)--(u);
\node[above] at (v) {$v_i$};
\draw[inc] (-.15,-1.25)--(v) node[pos=.35,above left,font=\small] {$g_{i-2}$};
\node[font=\small] at (1.4,-4.58) {Caterpillar};
\draw[->,thick,ink] (2.65,-1.53)--(3.55,-1.53);
\foreach \x/\y/\q in {4/0/ll,5/0/vl,6.6/0/vr,7.6/0/rr,5.8/-.62/vd,5.8/-1.15/bt,5.08/-1.72/bl,6.52/-1.72/br,5.08/-2.42/b,6.52/-2.42/c,5.8/-3.35/a,5.8/-4.09/uu} {
 \node[dot] (\q) at (\x,\y) {};}
\draw[h] (vl)--(vr)--(vd)--(vl);
\draw[h] (bt)--(bl)--(br)--(bt);
\draw[h] (b)--(c)--(a)--(b);
\draw[f] (ll)--(vl) (vr)--(rr) (vd)--(bt) (bl)--(b) (br)--(c) (a)--(uu);
\draw[inc] (4.1,-3.65)--(a) node[pos=.28,above,font=\small] {$g_{i-2}$};
\foreach \q/\txt/\pos in {b/b_i/left,c/c_i/right,a/a_i/right,uu/u_i/right} {\node[\pos,font=\small] at (\q) {$\txt$};}
\node[above] at (5.8,.02) {$v_i$};
\node[sea,font=\small] at (4.1,-1.53) {$B_i$};
\node[sea,font=\small] at (4.1,-2.99) {$A_i$};
\draw[ochre,densely dotted,thick,rounded corners=5pt] (4.39,-.91) rectangle (7.21,-2.75);
\node[font=\small] at (5.8,-4.58) {Matching instance};
\draw[f] (8,.0)--(8.65,0) node[right,black,font=\small] {free edge};
\draw[h] (8,-.52)--(8.65,-.52) node[right,black,font=\small] {triangle link};
\draw[inc] (8,-1.04)--(8.65,-1.04) node[right,black,font=\small] {incoming link};
\node[anchor=west,align=left,font=\small,ochre] at (8,-2.08) {Cut enforcing\\$x_{a_ib_i}+x_{a_ic_i}\ge1$};
\draw[->,thick,ochre] (7.95,-2.08)--(7.23,-2.08);
\end{tikzpicture}
\caption{Replacing the pendant edge at $v_i$ for $2\le i\le k$.
The unchanged links at $u_i$ are omitted. The dashed incoming link ends
outside the dotted cut, which forces the two edges from $a_i$ into
$A_i\setminus\{a_i\}$ to carry at least one unit in total.}
\label{fig:replace}
\end{figure}

\paragraph{From a tree to a matching.}
The links ending at internal path vertices are exactly $g_{i-2}$ for
$2\le i\le k$. Make the following changes.
\begin{enumerate}
\item For $2\le i\le k$ replace the pendant edge $u_i v_i$ by the free path
$u_i,A_i,B_i,v_i$ and double its middle edge. Move the end of
$g_{i-2}$ from $v_i$ to $A_i$. This keeps the original path cuts
unchanged and puts a single free edge between $B_i$ and $v_i$.
\item Expand every vertex of free degree three into a triangle of paid
links, one corner for each incident free edge. This includes all
$v_1,\ldots,v_k$, also $v_1$ whose pendant edge was unchanged.
In the triangle at $A_i$, call the corner matched to $u_i$ by the
name $a_i$, and call the other two corners $b_i,c_i$.
Attach $g_{i-2}$ to $a_i$.
\end{enumerate}
Write $A_i,B_i,v_i$ also for the resulting triangles.
Without the link $g_{i-2}$, the two triangles $A_i,B_i$ and their
incident free edges form the gadget used by de Azevedo~\cite[Figure~14(b)]{Aze}
to construct a family of MAP instances with ratio $4/3$.
Figure~\ref{fig:replace} shows our construction. The $k+2$ original leaves
survive. The $3k-2$ triangles contribute $3(3k-2)$ vertices, so there
are $10k-4$ vertices. Every vertex has exactly one free edge, and
the two formerly parallel edges have distinct endpoints. The graph
is simple.

\begin{lemma}[Cost of the triangles]\label{lem:triangle}
A vector of link values in $[0,1]$ is feasible on the matching instance
if and only if the original links satisfy~\eqref{eq:caterpillar} and
the two triangle edges at each corner have total value at least one.
Thus each triangle adds two to the integral optimum of the tree and
$3/2$ to its LP optimum. Every fractional optimum assigns $1/2$ to
each triangle edge.
\end{lemma}
\begin{proof}
Contract the triangles and identify $A_i,B_i,v_i$ at each modified
site. Every tree cut lifts, giving~\eqref{eq:caterpillar}. Singleton
cuts give the corner inequalities except at $a_i$. The dotted cut in
Figure~\ref{fig:replace} contains $b_i,c_i$ and all of $B_i$. Only
one free edge, leading to $v_i$, and the two links $a_i b_i,a_i c_i$
cross it. This gives the missing inequality.

Conversely, replace each triangle temporarily by a star joining
its three corners to a new center by unit edges. Extend any cut by
placing each center with the majority of its corners. This does not
increase the capacity, since each split triangle contributed at least
one unit. The stars and free edges form a subdivision of the modified
tree with its doubled middle edges. A nontrivial cut crossing fewer
than two of these unit edges must therefore cut a single bridge.
On the backbone the corresponding row of~\eqref{eq:caterpillar}
supplies a further unit. Neither strand of a doubled middle edge
can contain a bridge. On a pendant branch at $u_i$ the bridge
separates $u_i$ from every other leaf. All original links incident
to $u_i$ cross and supply one unit by the leaf inequality.
For $i\ge2$ the incoming link $g_{i-2}$ may also cross.
Thus every cut has capacity at least two.

Summing the three corner inequalities gives cost at least $3/2$ per
triangle, with equality exactly when each edge has value $1/2$. Integrally
a spanning path attains the lower bound of two.
\end{proof}

\begin{proof}[Proof of Theorem~\ref{thm:lower}]
Lemmas~\ref{lem:cat} and~\ref{lem:triangle} give
\begin{align*}
 I_k&=k+1+2(3k-2)=7k-3,\\
 L_k^*&=\sum_{i=0}^k\frac{2+(-1/2)^i}{3}+\frac32(3k-2)
       =\frac{31k}6-\frac{19}9+\frac{(-1/2)^k}{9}.
\end{align*}
Thus $I_k/L_k^*$ tends to $42/31$ as the number of vertices tends
to infinity. Already $k=3$ gives $I_3=18$ and
$L_3^*=107/8$, so $I_3/L_3^*=144/107>4/3$ on 26 vertices.
The fractional optimum is unique by the two lemmas. Every value is a multiple of $2^{-k}$,
since $2\equiv-1\pmod 3$ in the formula of Lemma~\ref{lem:cat}. Moreover,
\[
 f_{k-1}^*=\frac{2^k+(-1)^{k-1}}{3\cdot 2^k}
\]
has reduced denominator $2^k$ since the numerator is odd and
divisible by three.
\end{proof}

Exponential denominators alone already occur at optimal basic solutions
of MAP. Pritchard~\cite[Section~4]{Pritchard} constructs extreme points
of the subtour polytope with a perfect matching of unit entries and
a coordinate that is the reciprocal of a Fibonacci number. Make that
matching free and keep the remaining support as paid links. All degrees
are two, so this is optimal. In any convex decomposition into feasible
MAP vectors all degrees must stay two, preserving extremality. Here the
denominator is forced in the unique optimum of a family whose gap
exceeds $4/3$ for all sufficiently large $k$.

The limiting lower bound itself requires little precision. Assigning
$2/3$ to $g_0,f_k$ and $1/3$ to the other original links, as
in~\cite[Section~2]{CKKK}, and using value $1/2$ on the triangles gives a feasible
point in multiples of $1/6$ with the same leading term in its cost.

\section{Rounding half-integral solutions}\label{sec:half}

We prove Theorem~\ref{thm:half}. In this section the mandatory edges
may form an arbitrary graph. Double the capacities of a feasible
half-integral solution. Each mandatory edge and each link in $E_1$
has capacity two. The links of $E_{1/2}$ have capacity one, and we
discard all links of value zero. Every nontrivial cut has capacity
at least four.

Call the links of capacity one \emph{candidates}. We may \emph{delete}
a candidate, lowering its capacity to zero, or \emph{promote} it,
raising its capacity to two. The aim is to delete at least one third
of the candidates. We will need to delete at most two at a time.

\begin{lemma}\label{lem:move}
If a candidate remains, we can delete $d\in\{1,2\}$ candidates
and promote at most $2d$ others so that every nontrivial cut still
has capacity at least four.
\end{lemma}
\begin{proof}
Write $c(X)$ for the capacity of the cut of $X$ and $c(X,Y)$ for
the capacity between two disjoint sets. A shore $X$ with $c(X)=4$
is \emph{tight}. Its cut contains an even number of candidates.
If we split a tight shore $X$ into nonempty parts $P,Q$, then
\begin{equation}\label{eq:split-sector}
  2c(P,Q)=c(P)+c(Q)-c(X)\ge4,
\end{equation}
with equality precisely when both parts are tight.
Two cuts \emph{cross} if all four intersections of their shores
are nonempty. If two tight cuts cross, each uses at least two units
inside each shore of the other by~\eqref{eq:split-sector}. Hence all
four intersections are tight and the cuts have no positive edge in
common. This is the part of the structure of minimum cuts~\cite{DKL}
that we need.

\paragraph{Protecting one endpoint.}
Suppose we want to delete a candidate $uv$. Consider the tight shores
containing $u$ but not $v$ and containing no candidate internally.
If any exist, their intersection is also such a shore. Indeed, the
intersection contains $u$ and the union omits $v$, so repeated
submodularity gives tightness. By parity a second candidate leaves
this smallest shore. It must leave every shore in the family, since
none contains a candidate internally. One promotion therefore protects
all these cuts.

Choose an inclusion-minimal $R$ containing a candidate internally among
$V$ and all tight shores crossed by no tight cut. Suppose first that
no proper tight subset of $R$ contains a candidate internally.
Delete any candidate $uv$ inside $R$. Every tight cut through $uv$
has one shore strictly inside $R$, since it splits $R$ and cannot
cross it. Protecting both endpoints thus suffices. All other cuts
can afford the loss of one unit.

\paragraph{Three tight shores.}
Otherwise choose an inclusion-minimal tight $S\subsetneq R$ containing
a candidate internally. By the choice of $R$, some tight cut crosses
$S$. Take its shore $U$ inside $R$, possible since the cut splits $R$
and cannot cross it. Put
\[
 A=S\setminus U,\qquad D=S\cap U,\qquad B=U\setminus S .
\]
All three shores are tight, with $c(A,D)=c(D,B)=2$.
Neither $A$ nor $D$ contains an internal candidate by minimality of
$S$, so a candidate must join them. As $c(A,D)=2$, exactly two
candidates join them. Call them $e$ and $f$.

We would like a third tight shore, on the other side of $D$, that
also contains no candidate internally. For this purpose choose an
inclusion-minimal tight $C\subseteq B$ with $c(D,C)=2$.
Then $D\cup C$ is tight. Suppose a tight cut crosses $C$.
Choose its shore $Y$ meeting $D$ and omitting some vertex outside
$D\cup C$. This is possible since both shores meet the complement of
$C$ and there is a vertex outside $D\cup C$. If $D$ is split, choose
the side omitting such a vertex. If $D$ is intact, choose its side.

By submodularity, $D\cap Y$, $C\cap Y$, and $(D\cup C)\cap Y$
are all tight, since each corresponding union omits that exterior
vertex. Consequently,
\[
  2=c(D,C)\ge c(D,C\cap Y)\ge c(D\cap Y,C\cap Y)=2,
\]
contradicting the minimality of $C$. Thus no tight cut crosses $C$.
As $C\subsetneq R$, the choice of $R$ excludes internal candidates
in $C$.

\paragraph{When one deletion suffices.}
Suppose no tight subset of $D$ separates the endpoints in $D$ of
$e$ and $f$. Delete $e$ and promote $f$. This protects every tight
cut through $e$ that leaves $A$ and $D$ intact. A tight cut through
$e$ that splits $D$ cannot cross $D$, since it shares $e$ with
the cut of $D$. It has a shore in $D$ containing the endpoint of $e$
and therefore also the endpoint of $f$. Finally a tight cut through
$e$ that splits $A$ has a shore in $A$ for the same reason. Protect
the endpoint in $A$ by at most one more promotion.

\paragraph{When we delete two candidates.}
Let $P\subsetneq D$ be a tight shore containing the endpoint of $e$
in $D$ and missing that of $f$, interchanging $e,f$ if necessary.
All positive edges leaving $D$ go to $A$ or $C$ since the two
boundaries already account for $c(D)=4$. There are no internal
candidates in $D$. Thus parity at $P$ forces a candidate $p$
from $P$ to $C$. Since $c(D,C)=2$, there is exactly one more
candidate $q$ from $D$ to $C$. Its endpoint in $D$ lies outside
$P$, again by parity.

Delete $e,q$ and promote $p,f$ as in Figure~\ref{fig:sector}.
Protect the endpoints of $e$ in $A$ and $q$ in $C$ by at most two
further promotions. Neither protection needs the other deleted
edge, which misses the corresponding shore.

\begin{figure}[htbp]
\centering
\begin{tikzpicture}[x=1cm,y=1cm,font=\small,
 zone/.style={draw=ink,rounded corners=5pt,fill=ink!3},
 up/.style={sea,very thick},down/.style={ochre,dashed,very thick}]
\draw[zone] (0,0) rectangle (1.45,2.4);
\draw[zone] (3.45,0) rectangle (6.45,2.4);
\draw[zone] (8.45,0) rectangle (9.9,2.4);
\draw[ink,thin,densely dotted,rounded corners=3pt,fill=ink!7]
 (3.68,1.35) rectangle (6.22,2.20);
\node at (.72,1.2) {$A$};
\node at (4.95,1.78) {$P$};
\node at (4.95,.58) {$D\setminus P$};
\node[above] at (4.95,2.4) {$D$};
\node at (9.18,1.2) {$C$};
\draw[down] (1.03,1.78)--(4.05,1.78) node[midway,above] {$e$};
\draw[up] (5.85,1.78)--(8.87,1.78) node[midway,above] {$p$};
\draw[up] (1.03,.58)--(4.05,.58) node[midway,below] {$f$};
\draw[down] (5.85,.58)--(8.87,.58) node[midway,below] {$q$};
\foreach \x in {1.03,4.05,5.85,8.87}\foreach \y in {.58,1.78}{\fill[ink] (\x,\y) circle(1.6pt);}
\draw[up] (10.45,1.55)--(11.25,1.55) node[right,black] {promote};
\draw[down] (10.45,.85)--(11.25,.85) node[right,black] {delete};
\end{tikzpicture}
\caption{The four candidates leaving $D$. The tight shore $P$
separates the two left endpoints in $D$ and therefore also the two
right endpoints. The move preserves the capacity of each of the
two boundaries. The additional protections in $A$ and $C$ are omitted.}
\label{fig:sector}
\end{figure}
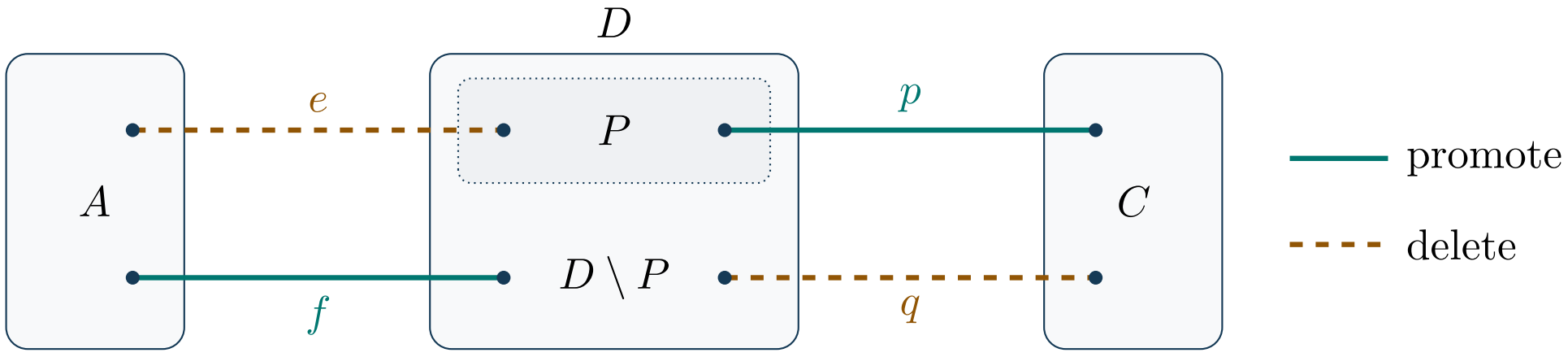

\paragraph{Checking the cuts.}
A cut that splits both $D$ and its complement retains four units
by~\eqref{eq:split-sector} applied to these two tight shores.
The deletions are internal to neither. The same argument applies
to a cut splitting both $A$ and $C$.

Suppose $D$ stays intact. If both $A$ and $C$ stay intact, the two
boundary capacities are preserved. If just one of $A,C$ is split,
only its boundary can lose capacity, and it loses at most one unit.
A tight cut at risk contains the deleted edge of this boundary
and hence cannot cross the split shore. It is protected at the
corresponding endpoint.

It remains to consider a nonempty shore $T\subsetneq D$. The only
candidates leaving $T$ are among the four in Figure~\ref{fig:sector}.
A net loss of one implies that $c(T)$ is odd, hence at least five.
A loss of two means that precisely $e$ and $q$ leave $T$ among
the four candidates. Among the candidates, only $e$ leaves
$T\cap P$, and exactly $e,p,q$ leave $T\cup P$. Both cuts
therefore have odd capacity. By submodularity,
\[
 c(T)+4\ge c(T\cap P)+c(T\cup P)\ge 5+5 .
\]
Hence $c(T)\ge6$, as required.
\end{proof}

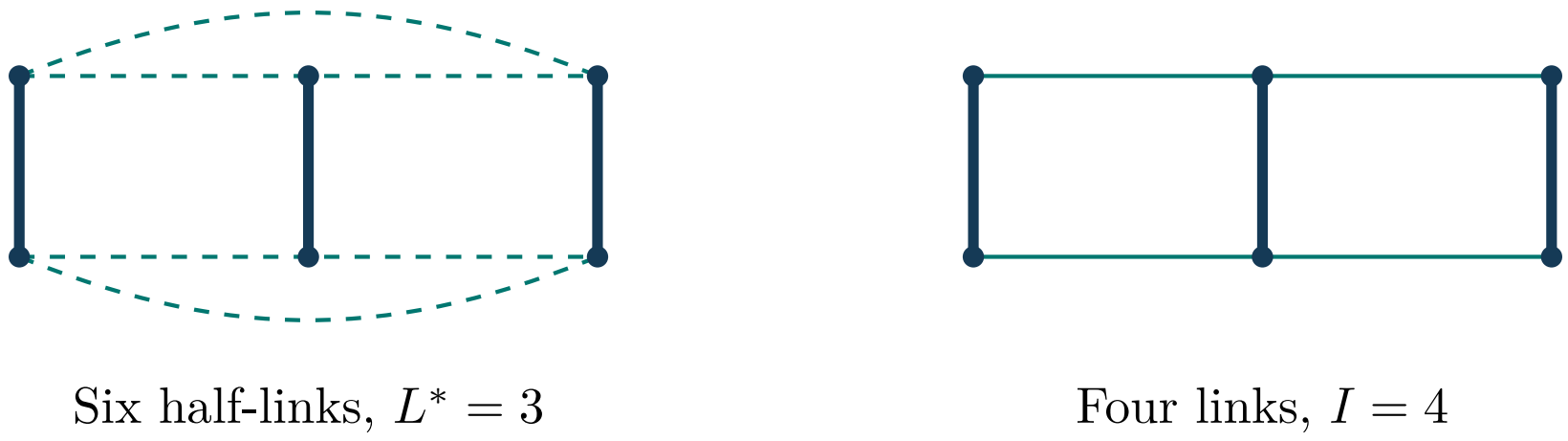
\begin{figure}[htbp]
\centering
\begin{tikzpicture}[x=1cm,y=1cm,font=\small,
 rung/.style={ink,line width=2.1pt}, edge/.style={sea,thick}, half/.style={edge,dashed}]
\foreach \offset/\i in {0/1,6.6/2}{
 \begin{scope}[xshift=\offset cm]
 \foreach \x in {0,2,4}{\draw[rung] (\x,0)--(\x,1.25);}
 \foreach \y in {0,1.25}{
  \ifnum\i=1
   \draw[half] (0,\y)--(2,\y)--(4,\y);
  \else
   \draw[edge] (0,\y)--(2,\y)--(4,\y);
  \fi
 }
 \ifnum\i=1
  \draw[half] (0,1.25) to[bend left=22] (4,1.25);
  \draw[half] (0,0) to[bend right=22] (4,0);
 \fi
 \foreach \x in {0,2,4}\foreach \y in {0,1.25}{\fill[ink] (\x,\y) circle(2.1pt);}
 \ifnum\i=1
  \node at (2,-1.06) {Six half-links, $L^*=3$};
 \else
  \node at (2,-1.06) {Four links, $I=4$};
 \fi
 \end{scope}}
\end{tikzpicture}
\caption{The triangular prism. The three vertical edges are free.
The dashed edges on the left have value $1/2$. The solid horizontal
edges on the right form an optimal augmentation.}\label{fig:prism}
\end{figure}

\begin{proof}[Proof of Theorem~\ref{thm:half}]
As long as candidates remain, try all moves of Lemma~\ref{lem:move}
in a fixed order, checking feasibility by a global minimum cut.
Each move changes at most six labels and strictly decreases the
number of candidates. This is a deterministic polynomial-time
algorithm. We do not have to enumerate the tight cuts.

In total, at most twice as many candidates are promoted as deleted.
At most $\lfloor 2b/3\rfloor$ of the $b$ original candidates are
therefore promoted. Divide the capacities by two and buy $E_1$
and the promoted links. All cuts have capacity at least two,
and the cost is at most $u+\lfloor 2b/3\rfloor$.
Applied to a half-integral optimum this gives $I\le 4L^*/3$.

For equality, take the prism used by Bamas, Drygala, and Svensson~\cite{BDS}
in Figure~\ref{fig:prism}. The rungs are free. Assign $1/2$ to each
of the six triangle edges. A nontrivial cut with no rung separates
whole pairs and crosses four links. A cut with exactly one rung must
split a triangle, so at least two links cross it. Thus the vector is
feasible. The singleton cuts give $L^*\ge3$, so $L^*=3$. Integrally
each vertex needs a paid edge, hence we need two links in each
triangle. Two aligned spanning paths together with the rungs give a
bridgeless ladder, so $I=4$.
\end{proof}

\section{Formalization in Lean}\label{sec:lean}

The Lean~4 formalization is available on Zenodo~\cite{LeanMAP} at
\href{https://doi.org/10.5281/zenodo.25530602}{\texttt{10.5281/zenodo.25530602}}.
Table~\ref{tab:formal} gives the correspondence with the declarations
in \href{https://github.com/Alimi-Moemke-Research/map-lean/blob/v1.0.0/Solution.lean}{\texttt{Solution.lean}}
of release \texttt{v1.0.0}, all in the namespace \texttt{MAPRegistry}.

\begin{table}[htbp]
\centering\small
\begin{tabular}{@{}lll@{}}
\toprule
Statement & Result & Lean declaration\\
\midrule
Theorem~\ref{thm:main} & Approximation algorithm & \texttt{three\_halves\_polytime}\\
Theorem~\ref{thm:lower} & Exact optima and denominator & \texttt{exact\_family}\\
                       & Asymptotic lower bound & \texttt{gap\_witness}\\
Theorem~\ref{thm:half} & Half-integral rounding & \texttt{half\_polytime}\\
                       & Sharp gap & \texttt{sharp\_gap}\\
Theorem~\ref{thm:copies} & Optimal expansion and ears & \texttt{Twins.optimal\_expansion\_polytime}\\
\bottomrule
\end{tabular}
\caption{The six formal statements. Each algorithmic statement
includes correctness and a polynomial running-time bound for the
same function.}\label{tab:formal}
\end{table}

For Theorem~\ref{thm:main} the input consists of a list of vertex names
and two edge tables. Each row gives a label and its two endpoints.
The output is a list of distinct paid labels. The comparison with
every feasible real vector holds for this one list. For
Theorem~\ref{thm:half} two additional input lists specify the ones
and the halves.

For Theorem~\ref{thm:copies} the algorithm returns the expanded graph,
the original vertex of each representative, and the number of copies.
For each starting vertex the theorem proves the existence of an ear
decomposition attaining this number.

In each case the formal running-time statement gives polynomial
bounds on time and space in the encoded input length on a deterministic
multitape Turing machine. The development uses Mathlib, CSLib, and
CSLib Frontier. We have presented some arguments in a shorter form.
In particular, Lemma~\ref{lem:move} uses the cut requirement four
after scaling, whereas the formal proof of the existence of a move
allows any positive multiple of four.

\section*{Concluding remarks}

The results of Section~\ref{sec:intro} leave a gap between $42/31$
and $3/2$. One question is whether $I\le 4m/3$ whenever $L^*=m$.
In this case all singleton cuts are tight at every LP optimum. The prism
attains equality, whereas the family in Section~\ref{sec:transfer}
has positive excess. For $L^*=m$ and $m\ge2$, our construction needs at most one
additional representative and no genuine pair has to be made flexible.
With $t$ ears and $s\in\{0,1\}$ repairs at the root, we buy
exactly $m-1+t+s$ links. Can we choose the root and the ears so that
$t+s\le \lfloor m/3\rfloor+1$?

\paragraph{Use of AI.}
The authors made extensive use of OpenAI's ChatGPT to develop
the algorithms and their analyses, construct the lower-bound family,
and find and check proofs. 
ChatGPT also generated our Lean~4 formalization~\cite{LeanMAP}, and helped us draft and
revise the manuscript. 
The authors take full responsibility for the content of this paper.

\begingroup
\small
\bibliographystyle{alpha}
\bibliography{MAP}
\endgroup
\end{document}